\documentclass[preprints,article,submit,moreauthors]{Definitions/mdpi}

\firstpage{1}
\pubvolume{1}
\issuenum{1}
\articlenumber{0}
\pubyear{2026}
\copyrightyear{2026}
\datereceived{ }
\daterevised{ }
\dateaccepted{ }
\datepublished{ }

\graphicspath{{figures/}{Definitions/}}
\makeatletter

\patchcmd{\maketitle}{pdfsubject={\@abstract}}{pdfsubject={Thermal memory in an amorphous-selenium photodetector}}{}{}
\makeatother
\newcommand{\ase}{a-Se}
\newcommand{\kb}{k_{\mathrm B}}

\Title{Thermal Memory in a Cryogenically Cycled Amorphous-Selenium Photodetector under Sustained Pulsed Illumination}

\Author{M. Rooks\textsuperscript{*}\orcidA{}, V. A. Chirayath\orcidB{}, and J. Asaadi\orcidC{}}

\AuthorNames{Michael Rooks, Varghese Anto Chirayath and Jonathan Asaadi}

\address{Department of Physics, University of Texas at Arlington, Arlington, TX 76019, USA}
\corres{michael.rooks@mavs.uta.edu}

\abstract{History-dependent charge trapping can modify carrier transport and photoresponse in amorphous selenium (a-Se), particularly during cryogenic operation. A windowless a-Se photodetector was conditioned at room temperature, cooled to about 80~K, held at that temperature, and then allowed to warm back to room temperature. Measurements were taken at six bias settings, with the applied voltage held constant and pulsed illumination maintained throughout each thermal cycle. These measurements are reanalyzed to quantify thermal memory by comparing the photoresponse during cooling and warming at matched temperatures. At each bias, the warming response exhibits a broad maximum. At these maxima, the warming responses are 2.9--3.7 times their respective cooling values at the same temperature. A two-component capture-and-release model incorporating thermally activated emission and continued optical excitation reproduces the warming response more closely than the restricted and elapsed-time models tested. Assuming an attempt-to-escape frequency of $10^{11}~\mathrm{s}^{-1}$, the model fit to measurements at an applied bias of $-530$~V yields an effective activation energy of 0.86~eV for the component that enhances the photoresponse. These findings show that the photoresponse of a-Se depends on temperature, applied bias, and the internal state established by prior thermal and illumination history, highlighting the importance of this history for the characterization and calibration of cryogenic photodetectors.}


\let\linenumbers\relax
\begin{document}

\section{Introduction}
A photodetector's response at a given temperature can depend on its preceding illumination and thermal history. In \ase{}, trapped charge can screen the internal electric field and alter the photocurrent, while temperature affects the rate at which trapped carriers are released~\cite{Jacobs2020,Tabak1970}. A thermal cycle can therefore reveal state evolution through differences between cooling and warming responses at the same temperature. Understanding this history dependence is important for the conditioning and calibration of cryogenic detectors.

Time-of-flight measurements in amorphous selenium showed that hole-current transients became more dispersive as the temperature fell below 203~K. Tabak attributed this behavior to the release of holes from shallow traps~\cite{Tabak1970}. Li et al. later used the rise times of ionization pulses produced by 122~keV gamma rays in \ase{} to extract electron and hole mobilities~\cite{Li2021}. Studies of lateral \ase{} photodetectors have examined their response to low photon fluxes and vacuum-ultraviolet light~\cite{Rooks2026Characterization}. Other measurements have examined how charge transport and multiplication depend on field and temperature~\cite{Rooks2026Transport}. Rooks et al. measured the photoresponse of a windowless lateral \ase{} detector under pulsed illumination from a xenon flashlamp. With the bias held fixed, the detector was conditioned at room temperature and cooled to about 80~K. After a cryogenic hold, it was allowed to warm back to room temperature. The photoresponse exhibited a broad maximum during warming~\cite{Rooks2023}. The present analysis quantifies the warming enhancement by comparing the response to individual flashes during cooling and warming at the same temperature and bias. A phenomenological capture-and-release model draws on classic descriptions of charge trapping and thermal release~\cite{RandallWilkins1945,GarlickGibson1948}. The model tests whether competition between two populations, one whose occupation enhances the photoresponse and one whose occupation suppresses it, can reproduce the broad warming maximum. The fitted activation energies are effective parameters that describe how the two populations evolve during thermal cycling. The model describes their net effects on the measured photoresponse, while the individual microscopic processes of electron--hole pair generation, field-assisted separation, recombination, carrier transport, trapping, and thermal release remain unresolved.

Earlier measurements of thermally stimulated current in amorphous selenium provide evidence for the release of trapped charge during warming. Hoshino and Miyata cooled illuminated \ase{} samples and measured current during subsequent warming in darkness~\cite{Hoshino1981}. Their method-dependent activation energies spanned 0.6--1.1~eV, which they interpreted as evidence for distributed deep states. Kang et al. observed two thermally stimulated current peaks in bulk \ase{}, one near 220~K with an activation energy of 0.20--0.22~eV and another near 330~K with an activation energy of 1.04--1.10~eV~\cite{Kang1991}. Measurements of stabilized \ase{} have also demonstrated that illumination and intervening dark times affect transient photoresponse through trapped charge and field redistribution~\cite{Jacobs2020}. Both thermal release and optical history are consequently relevant when interpreting a warming trajectory.

\begin{figure}[H]
\centering
\includegraphics[width=\linewidth]{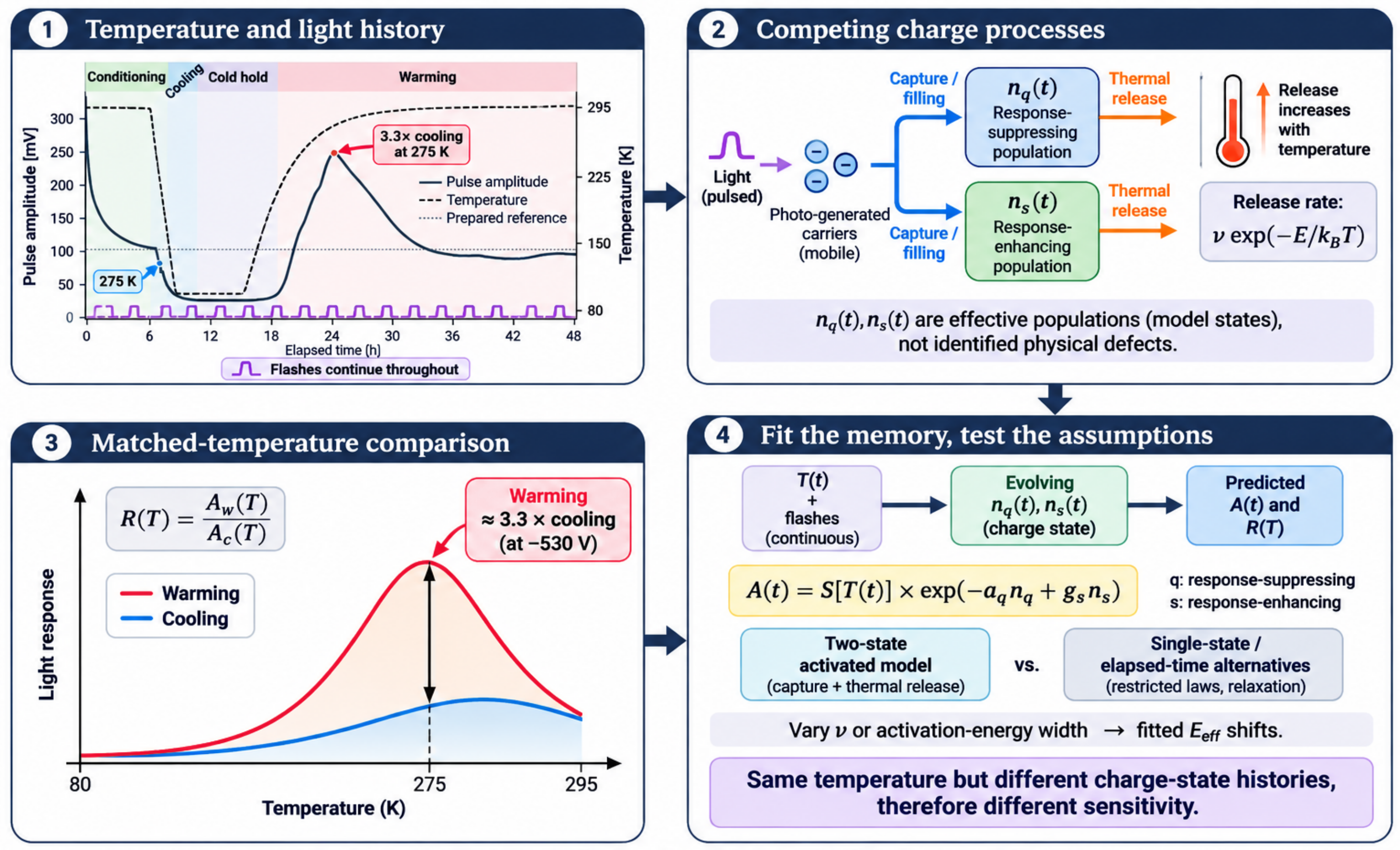}
\caption{Thermal history, matched-temperature comparison, and response model for the $-530$~V run. \textbf{(1)} Pulse amplitude (left axis) and detector temperature (right axis) through conditioning, cooling, the cold hold, and warming. Both curves show five-minute medians. The dotted line marks the median amplitude near the end of conditioning. The colored markers identify the two passages near 275~K; the flash symbols indicate pulsed illumination throughout the run. \textbf{(2)} Optical capture and thermal release change the occupations of two effective trap populations in the model. \textbf{(3)} Schematic cooling and warming branches illustrate the ratio of the measured median amplitudes at a common temperature. \textbf{(4)} The model follows both occupations along the recorded temperature history to predict the warming-to-cooling ratio. The measured cooling amplitude sets the scale for the reconstructed warming response.}
\label{fig:history}
\end{figure}

Panel~1 of Figure~\ref{fig:history} illustrates a thermal cycle using the measurement taken with the detector biased at $-530$~V, one of six bias conditions studied. After 6~h of conditioning under pulsed illumination at 295~K, the detector was cooled to 80~K at a controlled rate over 2~h. After the 6~h hold at 80~K, the detector warmed to 295~K over about 23~h. Pulsed illumination continued throughout, so the response to a flash could be compared at the same temperature and bias during cooling and warming. Within a 1~K window centered at 275~K, the median pulse amplitude increased from 74.9~mV during cooling to 247.2~mV during warming, about 3.3 times the cooling amplitude (panel~3).

Each flash generates carriers in the \ase{}, some of which can be captured by vacant traps. As the detector warms, thermal release becomes faster while pulsed illumination continues to supply carriers~\cite{Chen1977}. The fraction of occupied traps can therefore differ between cooling and warming even at the same temperature and bias. A capture-and-release model represents this history through two effective trap populations (panel~2 of Figure~\ref{fig:history}). Occupation of one suppresses the pulse amplitude, while occupation of the other enhances it. Across six bias conditions, the analysis quantifies the warming excess, defined as the warming response minus the cooling response at the same temperature and bias. For the $-530$~V dataset, the warming excess was checked first by fitting a representative cooling pulse shape to individual waveforms to estimate their amplitudes and second by integrating the waveforms to measure their areas. As outlined in panel~4, fits to the warming-to-cooling response ratio test whether both components are needed and estimate the enhancing component's effective activation energy for an assumed attempt-to-escape frequency.
\section{Materials and Methods}
\subsection{Device, excitation and thermal cycle}
The data originate from the experiment described in Ref.~\cite{Rooks2023}. All six datasets were acquired with the same windowless photodetector, which had a nominally 1.2~$\mu$m thick layer of \ase{} on interdigitated electrodes with no charge-blocking layer. The electrode spacing was $146.6\pm2~\mu$m. Applied biases of $\pm400$, $\pm530$, and $\pm750$~V provided three field magnitudes, with positive and negative bias corresponding to electron and hole collection, respectively. At each bias, a xenon flashlamp illuminated the detector throughout the thermal cycle illustrated in panel~1 of Figure~\ref{fig:history}. Pulse amplitudes and areas were extracted from the output waveforms of a charge-sensitive amplifier. During room-temperature conditioning, the xenon flashlamp illuminated the detector at 2~Hz for approximately 6~h before cooling began~\cite{Rooks2023}. Each recorded waveform was paired with its temperature record by acquisition index. Independent sensors on a dummy device and the heat exchanger showed no observable temperature lag, and the original measurements found that the lamp output was stable to within 1\% over more than 12~h~\cite{Rooks2023}.

For the $-530$~V dataset, the median pulse amplitude from 5.5 to 5.9~h defines the end-of-conditioning reference shown by the dotted line in panel~1 of Figure~\ref{fig:history}. To determine the warming excess, each warming measurement was compared with the cooling response at the same temperature. The model followed the recorded temperature history from the end of conditioning through cooling, the cold hold, and warming to 295~K. The detector reached 295~K about 37~h into the measurement, and data collection continued near room temperature until about 48~h. Section~\ref{sec:waveform-selection} describes the measurements used to fit the model.

\subsection{Matched-temperature observables}
For each applied bias, the detector passed through the same temperatures during cooling and subsequent warming under continued pulsed illumination. If the response depended only on temperature and bias, the two phases would yield the same median pulse amplitude at a given temperature. A systematic difference therefore provides a measure of thermal memory. Taking the cooling response as the reference, the difference in median pulse amplitude gives the warming excess, and the ratio gives the relative enhancement illustrated in panel~3 of Figure~\ref{fig:history}.

Let $A_c(T)$ and $A_w(T)$ denote the median pulse amplitudes measured during cooling and warming, respectively, in a temperature window centered at $T$. The warming excess $D(T)$ and relative enhancement $R(T)$ are given by
\begin{equation}
D(T)=A_w(T)-A_c(T), \qquad R(T)=\frac{A_w(T)}{A_c(T)}.
\label{eq:contrast}
\end{equation}
For all six bias conditions, the comparison included only 1~K windows with at least three measurements during cooling and three during warming.

Each waveform was baseline-corrected using the mean voltage in a pretrigger interval. A 150~kHz low-pass filter was then applied to suppress high-frequency noise. The peak magnitude of the filtered waveform gives the pulse amplitude plotted in panel~1 of Figure~\ref{fig:history}.

Pulse area provides a check on whether the warming enhancement extends beyond the peak. For the selected $-530$~V waveforms, the sign of the baseline-corrected voltage was reversed so that the main pulse was positive. The resulting voltage was integrated before filtering using the trapezoidal rule. Integration over 0--300~$\mu$s and 0--600~$\mu$s gives two measures of pulse area in mV$\,\mu$s. The longer interval includes part of the negative tail, allowing its contribution to the cooling--warming comparison to be assessed.

As a second check on the warming enhancement, pulse amplitudes were also estimated by template fitting. In each temperature window, the median filtered cooling waveform was normalized to a peak of one to form a pulse template. The same template was fitted to individual cooling and warming waveforms. Because the template had unit peak, its fitted scale factor gave the estimated pulse amplitude in mV. Before fitting, each selected raw waveform was averaged in blocks of 25 samples, each spanning about 0.5~$\mu$s. The fit covered $-15$ to 850~$\mu$s relative to the trigger and allowed for small shifts in pulse timing ($\pm10~\mu$s) and baseline ($\pm10$~mV).

\subsection{Waveform selection and fitting data}
\label{sec:waveform-selection}
To test whether the warming enhancement depended on how the response was measured, the peak amplitude, template-fitted amplitude, and pulse areas integrated over 0--300~$\mu$s and 0--600~$\mu$s were compared using the same 1,430 waveforms from the $-530$~V dataset. The sample included pulses recorded near the end of room-temperature conditioning and during cooling and warming.

For each of the four response measures, a kinetic fit estimates the model parameters by fitting the predicted conditioning response and warming-to-cooling ratios to the measured values. The capture-and-release rate equations govern how trap occupation evolves over the measured temperature history. For these fits, cooling and warming pulses were selected from 58 temperature windows, each 1~K wide, with centers spaced every 2~K from 180.5 to 294.5~K. This range was chosen because the pulses were weaker below 180~K and the four measures gave less consistent estimates of the warming enhancement. Within each temperature window, up to 12 pulses from each phase were selected at evenly spaced points in the acquisition sequence. When fewer than 12 pulses were available in a phase, all were included. In every window, the median temperatures of the selected cooling and warming pulses differed by at most 0.20~K.

Conditioning pulses were selected from the same 5.5--5.9~h period used to establish the conditioning reference in panel~1 of Figure~\ref{fig:history}. To retain information about how the response varied before cooling, this 24-minute period was divided into four 5-minute intervals and a final 4-minute interval. A single pulse template was used throughout conditioning. For each of the four measures, the median response in each interval provided a record of the detector response leading into cooling.

\subsection{Charge capture, thermal release and detector response}
The matched-temperature comparison measures how much the detector response changes between cooling and warming. To test whether charge capture and thermal release can account for this change, the model in panels~2 and~4 of Figure~\ref{fig:history} follows the occupation of two effective trap populations through the thermal cycle. Pulsed illumination supplies carriers that can fill vacant traps, and trapped carriers can escape at a rate that increases with temperature. The fraction of traps occupied at a given temperature therefore depends on the detector's preceding illumination and thermal history.

For each population $i$, the thermal release rate is described by the Arrhenius law,
\begin{equation}
 e_i(T)=\nu_i\exp\!\left(-\frac{E_i}{\kb T}\right),
 \label{eq:arrhenius}
\end{equation}
where $\kb$ is Boltzmann's constant, $\nu_i$ is the attempt-to-escape frequency, and $E_i$ is the effective activation energy at the applied bias~\cite{Kabir2013}. The parameter $p_i$ represents the effective fraction of vacant traps filled per recorded interval. Thermal release then reduces the occupied fraction over the time $\Delta t_j$ until the next record,
\begin{align}
 n_{i,j}^{+}&=n_{i,j}^{-}+p_i(1-n_{i,j}^{-}),\\
 n_{i,j+1}^{-}&=n_{i,j}^{+}\exp[-e_i(T_{j+1/2})\Delta t_j].
 \label{eq:update}
\end{align}
Here $n_{i,j}^{-}$ and $n_{i,j}^{+}$ are the occupied fractions immediately before and after filling, and $T_{j+1/2}$ is the midpoint temperature of the interval.

To relate trap occupation to the measured pulse response, the model assumes that occupation of one population, $q$, suppresses the response, while occupation of the other, $s$, enhances it,
\begin{equation}
 A(t)=S(T(t))\exp[f(t)],\qquad f(t)=-a_qn_q(t)+g_sn_s(t).
 \label{eq:observation}
\end{equation}
The function $f(t)$ gives the net effect of trap occupation on the logarithm of the pulse amplitude relative to $S(T)$. The dimensionless coefficients $a_q$ and $g_s$ set the strengths of response suppression by the occupied fraction $n_q(t)$ and response enhancement by the occupied fraction $n_s(t)$, respectively. Here $S(T)$ is the response factor common to cooling and warming at the same temperature and bias. It cancels in the warming-to-cooling ratio $R(T)$. Taking the logarithm then expresses the relative enhancement as the sum of two contributions, each proportional to the change in occupation between cooling and warming,
\begin{equation}
 \ln R(T)= -a_q[n_q(t_w)-n_q(t_c)]+g_s[n_s(t_w)-n_s(t_c)].
 \label{eq:ratio_model}
\end{equation}
The times $t_c$ and $t_w$ correspond to the cooling and warming measurements in the same temperature window.

For the $-530$~V dataset, each of the four waveform measures was fitted separately using its own cooling reference and conditioning data. The calculation began 5.5~h after illumination started, during room-temperature conditioning. At that point, the suppressing population was assumed to have reached equilibrium under repeated illumination. The initial occupation of the enhancing population was fitted, with the change in response across the five conditioning intervals providing a constraint. Both populations then evolved through cooling, the cold hold and warming. The cold-hold data were excluded from the fit because the integrated pulse areas could fall below zero, where their logarithms are undefined.

The nominal fits assumed an attempt-to-escape frequency of $10^{11}$~s$^{-1}$, of the same order as values inferred from thermally stimulated current and transient photocurrent measurements in \ase{}~\cite{Hoshino1981,Adriaenssens2008}. Additional fits varied this frequency from $10^9$ to $10^{13}$~s$^{-1}$ to determine how the inferred activation energy depended on that assumption. Fits with only one trap population tested whether both were needed, and a model with temperature-independent relaxation times tested whether elapsed time alone could describe the warming enhancement. For each fit, multiplying the measured cooling response by the predicted ratio gave the predicted warming response. Agreement was summarized by the root-mean-square difference between predicted and measured warming responses, expressed as a percentage of the largest measured warming response in the fitted range (Appendix~\ref{app:model}).

\section{Results}
\subsection{Warming excess at matched temperature}
\begin{figure}[H]
\centering
\includegraphics[width=0.95\linewidth]{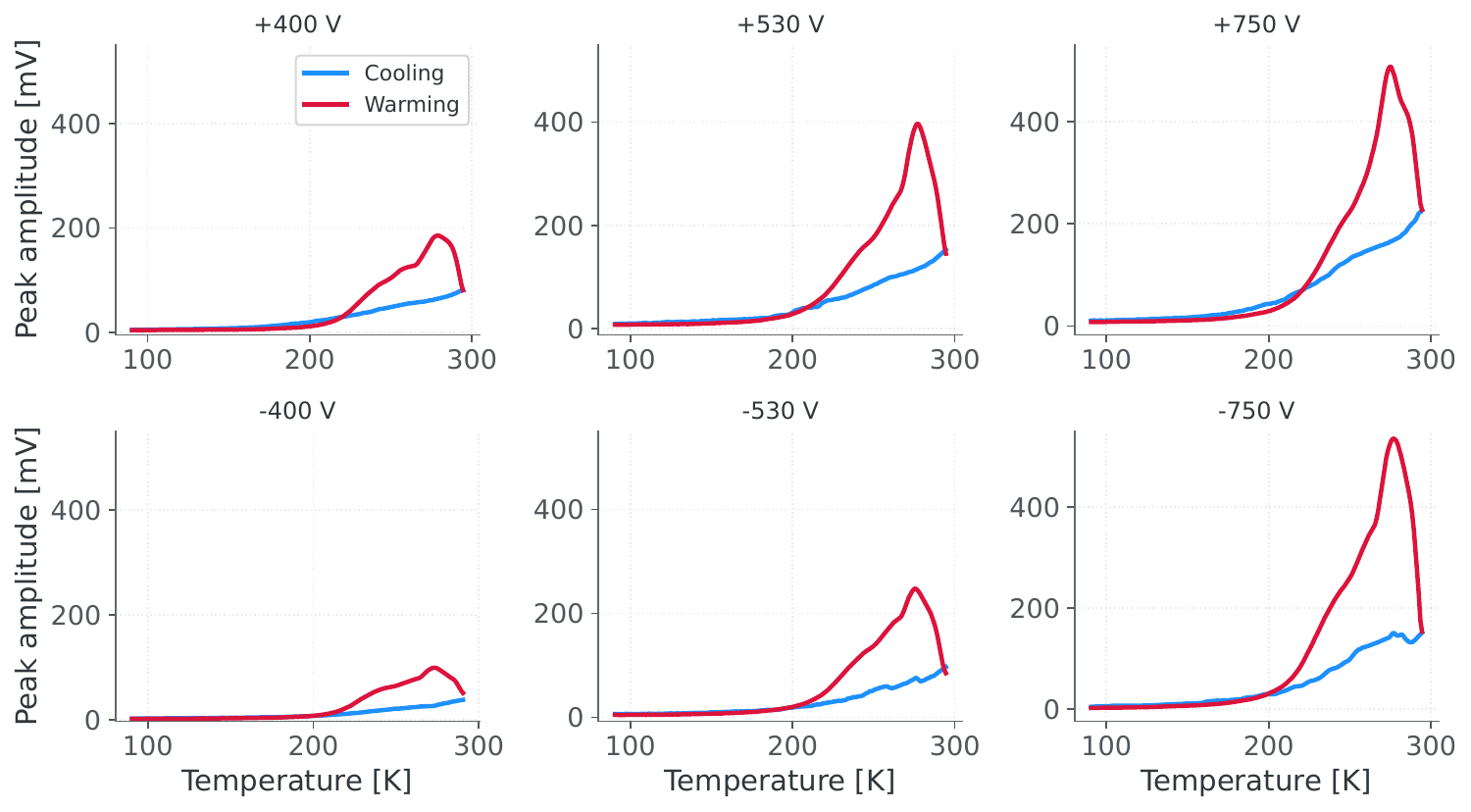}
\caption{Median response during cooling and warming at each of the six biases applied to the same detector. Both the broad enhancement and its dependence on operating condition are visible. The detailed waveform and multi-observable kinetic tests below concern $-530$~V.}
\label{fig:six}
\end{figure}

Figure~\ref{fig:six} compares the median pulse amplitude during cooling and warming at each of the six applied biases. At each polarity, the median pulse amplitude increased with electric field magnitude during both cooling and warming. At both polarities and all three voltage magnitudes, the pulse amplitude rose to a broad maximum during warming and then declined as the detector approached room temperature. The maxima occurred between 273.5 and 278.5~K. At each maximum, the median warming amplitude was 2.87--3.68 times the cooling amplitude in the same 1~K temperature window (Table~\ref{tab:bias}). At $+530$ and $-530$~V, the warming maxima occur at 277.5 and 275.5~K, respectively. The peak pulse amplitude is larger at positive bias (396.7 versus 247.8~mV), although the warming-to-cooling ratios at the respective maxima are similar (3.41 versus 3.29; Table~\ref{tab:bias}).

\begin{table}[H]
\centering
\caption{Median pulse amplitudes at the warming maximum for each applied bias.
$T_\mathrm{pk}$ is the center of the 1~K bin with the largest median
warming amplitude. $A_c$ and $A_w$ are the median cooling and warming
amplitudes in that bin. Across the six biases, each bin contained 12--23 cooling pulses
and 262--331 warming pulses. Superscripts and subscripts give the distances from each
median to the upper and lower limits of its within-bin 95\% confidence interval.
The final column gives the ratio of the two medians.}
\label{tab:bias}
\begin{tabular}{rrrrr}
\toprule
Bias (V) & $T_\mathrm{pk}$ (K) & $A_c$ (mV) & $A_w$ (mV) & $A_w/A_c$ \\
\midrule
$+400$ & 278.5 & $64.5^{+0.5}_{-0.5}$  & $185.5^{+0.3}_{-0.1}$ & 2.87 \\
$-400$ & 273.5 & $26.9^{+0.3}_{-0.2}$  &  $99.3^{+0.2}_{-0.1}$ & 3.68 \\
$+530$ & 277.5 & $116.4^{+0.5}_{-0.7}$ & $396.7^{+0.4}_{-0.5}$ & 3.41 \\
$-530$ & 275.5 & $75.4^{+1.4}_{-0.8}$  & $247.8^{+0.3}_{-0.3}$ & 3.29 \\
$+750$ & 274.5 & $164.8^{+0.8}_{-0.8}$ & $507.2^{+0.6}_{-0.5}$ & 3.08 \\
$-750$ & 276.5 & $150.7^{+0.3}_{-0.1}$ & $535.6^{+0.3}_{-0.3}$ & 3.55 \\
\bottomrule
\end{tabular}
\end{table}

At $-530$~V, the largest warming excess ranged from 172 to 174~mV for temperature window widths of 0.5, 1, and 2~K.

By the last hour of recording, 47--48~h after illumination began, the detector temperature was near 296.1~K and the median pulse amplitude had fallen to 87.3~mV. This was about 12\% below the end-of-conditioning value of 99.0~mV at 295.4~K. This final hour provides a comparison at room temperature after the thermal cycle. The model fit ended earlier, when the detector reached 295~K during warming.

\subsection{Pulse amplitude, duration and area}
\begin{figure}[H]
\centering
\includegraphics[width=0.95\linewidth]{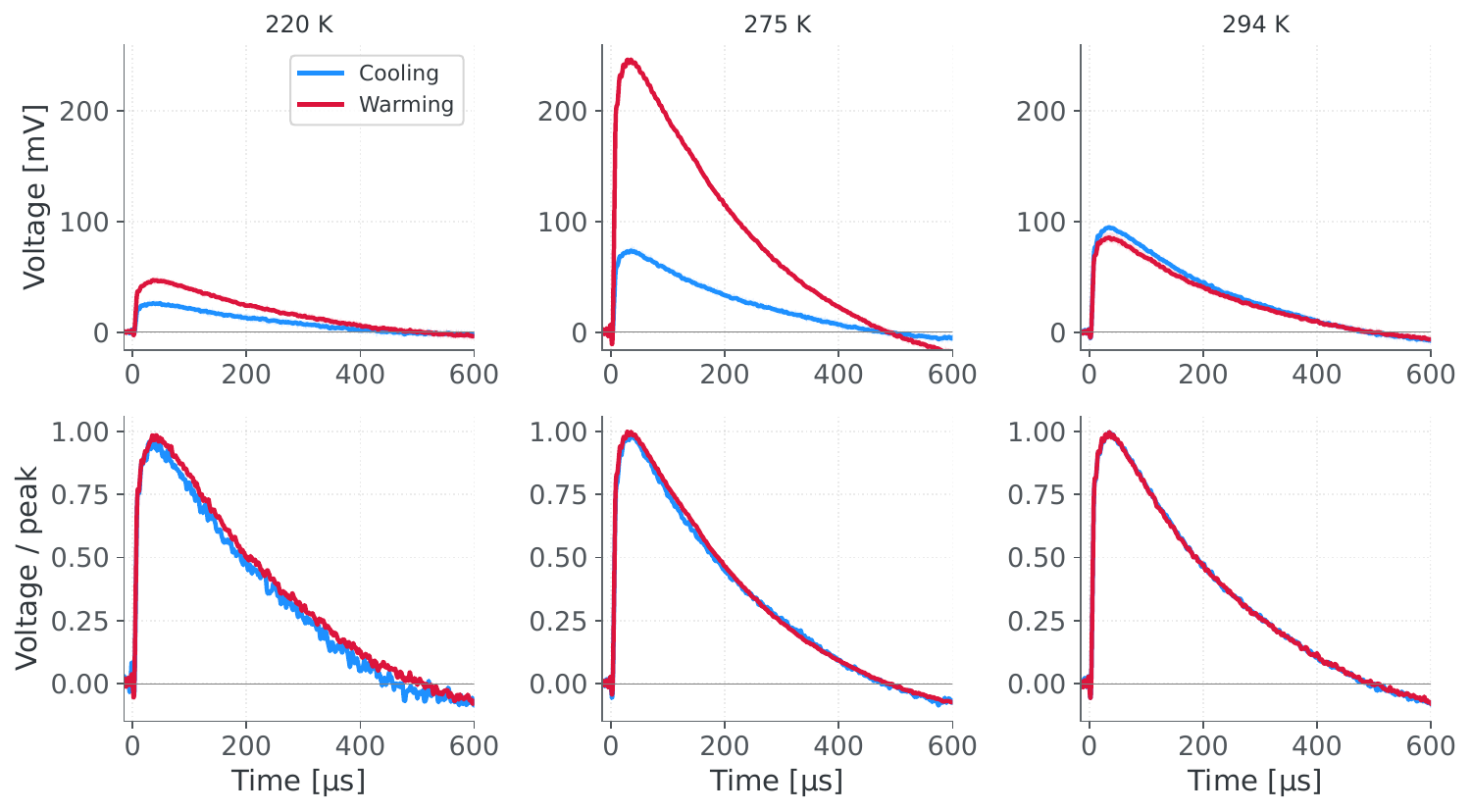}
\caption{Cooling and warming traces at matched temperatures for $-530$~V. Top: median filtered traces and the 10th--90th percentile spread of block-averaged raw traces. Bottom: each filtered trace is normalized to its own peak before taking the median. Each curve is the median of 12 traces. Positive magnitude denotes the baseline-subtracted negative-polarity response. Near the warming maximum, the large amplitude difference accompanies modest normalized-shape changes.}
\label{fig:waveforms}
\end{figure}

To compare pulse shapes at $-530$~V, 12 cooling pulses and 12 warming pulses were selected from each of three 1~K windows centered at 220, 275, and 294~K. Figure~\ref{fig:waveforms} shows the median waveforms at these temperatures. The upper panels show the median filtered waveforms in mV. In the lower panels, each pulse was normalized to its own peak before the median was taken, allowing the shapes to be compared directly. Near 275~K, the peak amplitude during warming was about 3.3 times its cooling value, while the median full width at half maximum increased by only 6.3\%, from 171.3 to 182.2~$\mu$s. The inspected waveforms had rounded peaks and showed no evidence of clipping at the digitizer limits.

The enhancement near 275~K was also evident when the amplitude was estimated from the pulse shape. Fitting the same template, constructed from the cooling waveforms at that temperature, to both cooling and warming pulses gave a warming-to-cooling amplitude ratio of 3.35. Integrating the baseline-corrected waveforms gave pulse-area ratios of 3.42 over 0--300~$\mu$s and 3.44 over 0--600~$\mu$s. Extending the integration into the negative tail therefore had little effect on the measured enhancement. Integration windows ending at 100 and 850~$\mu$s gave ratios between 3.40 and 3.51. The peak-amplitude ratio also changed little with the baseline correction, reaching 3.32 with a baseline taken just before the trigger and 3.34 with a linear pretrigger baseline.

At 100--150~K, the pulses were weaker, and the peak amplitude, template-fitted amplitude, and area integrated over the longer window gave less consistent estimates of the warming enhancement. For this reason, the model fits used the 180--295~K range described in Section~\ref{sec:waveform-selection}.

\subsection{Capture-and-release model comparison}
\begin{figure}[H]
\centering
\includegraphics[width=0.95\linewidth]{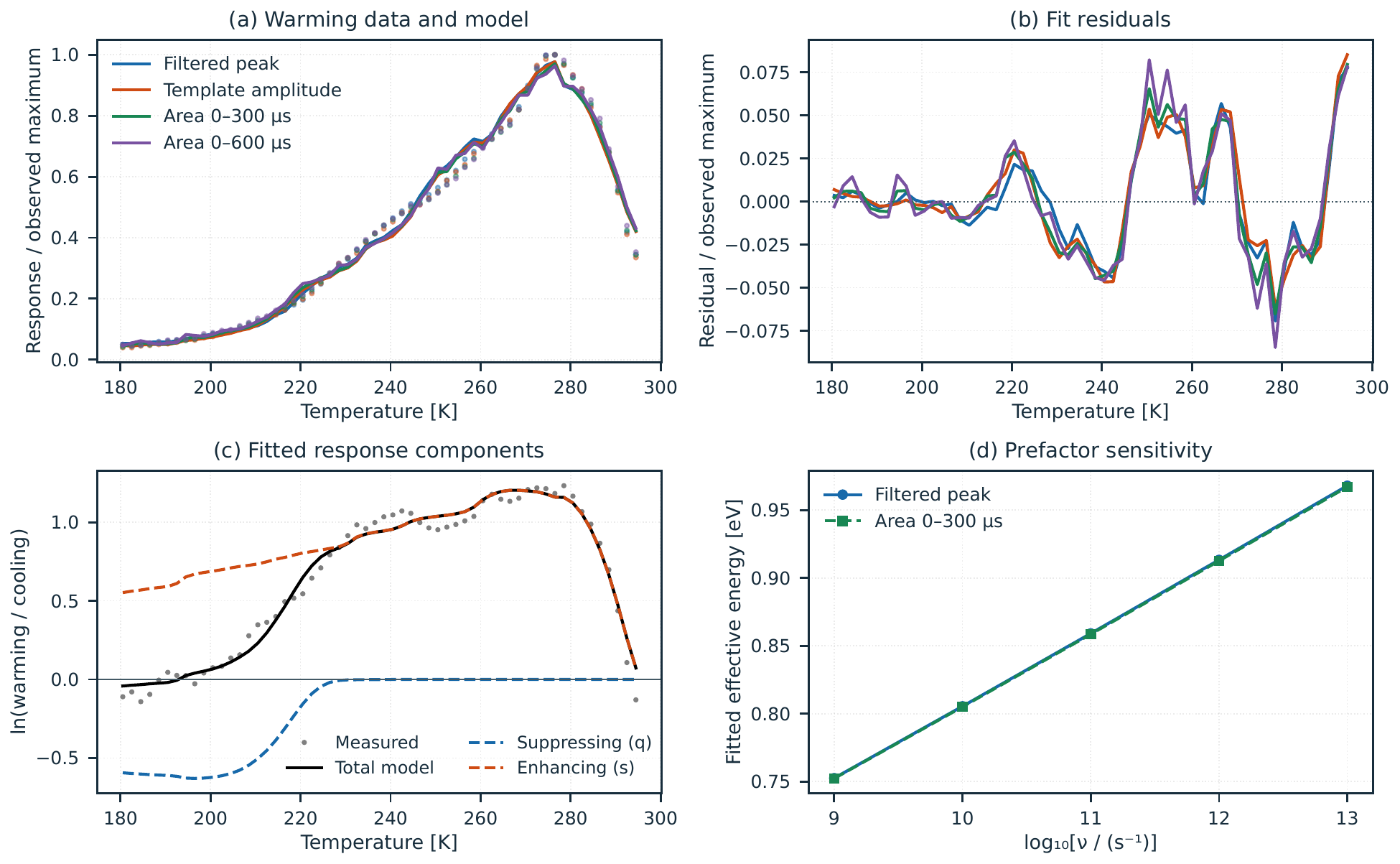}
\caption{Kinetic interpretation and sensitivity at $-530$~V. (a) Points show measured warming responses. Lines show the measured cooling response multiplied by the fitted warming-to-cooling ratio. Each observable is normalized to its measured warming maximum. (b) Model-minus-observation residuals with the same normalization. (c) Fitted decomposition of $\ln R$ into the $q$ and $s$ terms in Equation~\eqref{eq:ratio_model}. (d) Effective energy after refitting at alternative common release prefactors, for peak and raw 0--300~$\mu$s area. Both observables show nearly the same prefactor dependence.}
\label{fig:kinetics}
\end{figure}

The pulse amplitude and area both increased during warming at $-530$~V. To test whether charge capture and thermal release could account for this enhancement, the two-component model was fitted separately to each of the four waveform measures. Figure~\ref{fig:kinetics}(a) compares the measured and reconstructed warming responses, both normalized to the measured warming maximum for each waveform measure. For all four measures, the model reproduces the broad rise in response, the maximum near 275~K, and the subsequent decline. Figure~\ref{fig:kinetics}(b) shows the difference between the reconstructed and measured responses. For peak amplitude, the largest discrepancy is about 7.7\% of the measured warming maximum.

Figure~\ref{fig:kinetics}(c) shows how the two fitted trap populations contribute to the logarithm of the warming-to-cooling peak-amplitude ratio, $\ln R(T)$. Occupation of population $q$ suppresses the pulse amplitude, while occupation of population $s$ enhances it. At 180.5~K, the fitted contributions to $\ln R$ are $-0.59$ from $q$ and $+0.55$ from $s$. These contributions nearly cancel, giving a fitted warming-to-cooling amplitude ratio close to one. Above about 240~K, the contribution from $q$ becomes negligible. In this temperature range, the fitted difference in occupation of $s$ between warming and cooling accounts for most of the enhancement and its decline.

\begin{figure}[H]
\centering
\includegraphics[width=0.95\linewidth]{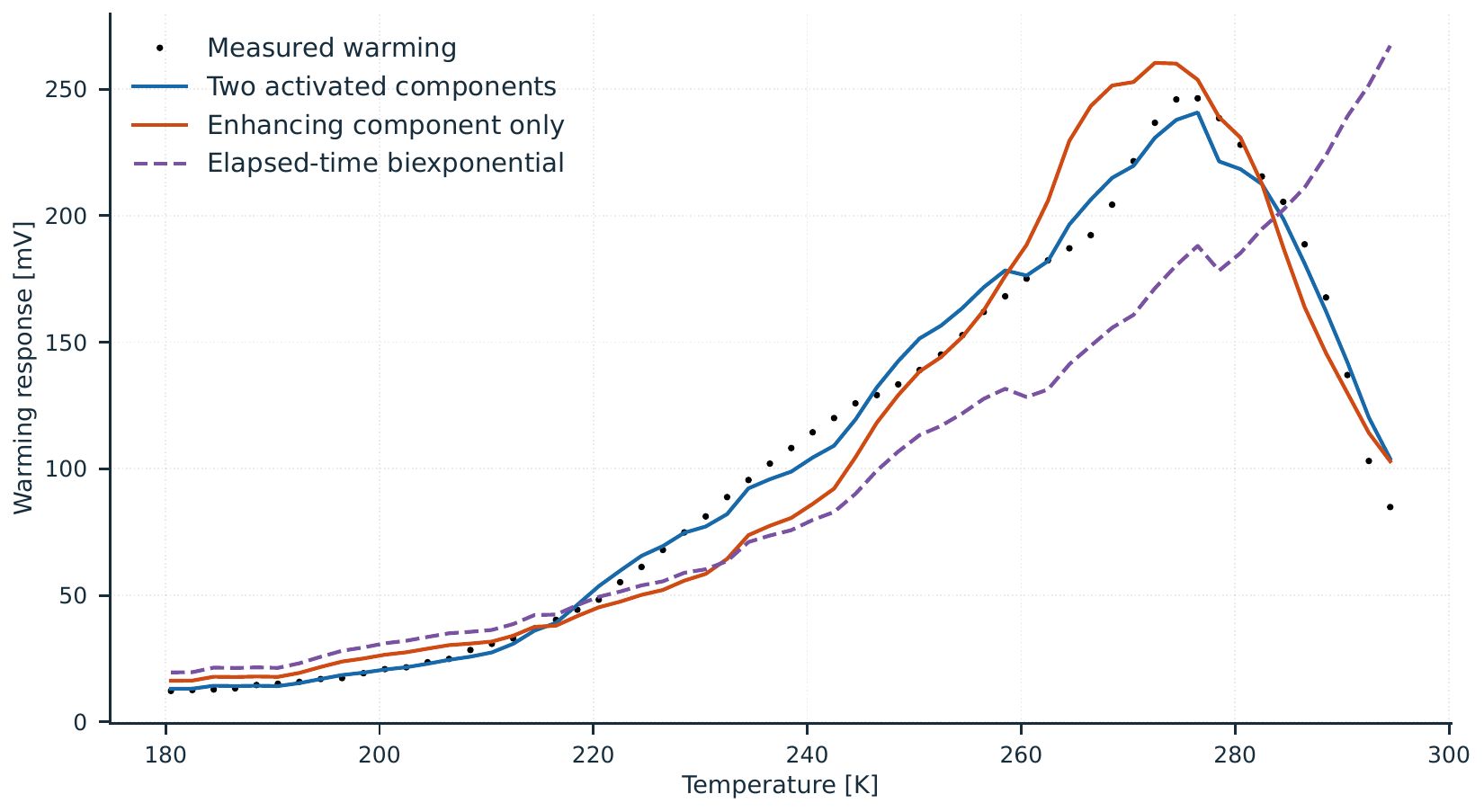}
\caption{Peak-response reconstructions from the two-component activated law, its enhancing-only restriction and an elapsed-time biexponential, evaluated against the same observations and cooling reference. The preparation constraint is retained in each fit. Table~\ref{tab:models} reports the objective and amplitude-space error.}
\label{fig:comparators}
\end{figure}

Table~\ref{tab:models} compares how closely each model reproduces the measured warming peak amplitudes across the same temperature windows. Figure~\ref{fig:comparators} shows the reconstructed warming curves. Using the measured cooling amplitude alone as a reference gives a root-mean-square (RMS) error of 34.1\% of the measured warming maximum. Allowing the response to relax with elapsed time reduces this error to 18.3\%. A model with capture and thermal release in the enhancing population alone gives an error of 7.0\%. Including the suppressing population reduces the error to 2.9\%, with seven fitted parameters compared with four for either simpler model. The fitted suppressing contribution is largest in magnitude at low temperature (Figure~\ref{fig:kinetics}c). Including it also improves the fit near the warming maximum (Figure~\ref{fig:comparators}).

\begin{table}[H]
\centering
\caption{Peak-response comparison under the same preparation constraint and warming windows. The fits minimize $J$, the composite least-squares objective for the warming-to-cooling log ratios and conditioning measurements (Appendix~\ref{app:model}). The elapsed-time and enhancing-only laws each have four fitted parameters; the two-component activated law has seven. RMS error summarizes agreement with the measured warming amplitudes after fitting and is expressed as a percentage of the measured warming maximum.}
\label{tab:models}
\begin{tabular}{lrrr}
\toprule
Response law & Parameters & $J$ & RMS error (\%) \\
\midrule
Cooling reference only & 0 & -- & 34.06 \\
Elapsed-time biexponential & 4 & 7.983 & 18.29 \\
Enhancing component only & 4 & 2.107 & 7.04 \\
Both activated components & 7 & 0.301 & 2.92 \\
\bottomrule
\end{tabular}

\end{table}

\subsection{Effective activation energy of the enhancing component}
At $-530$~V, all four waveform measures gave an effective activation energy $E_s$ near 0.86~eV for the enhancing component. With the attempt-to-escape frequency fixed at $10^{11}~\mathrm{s}^{-1}$, the fitted values ranged from 0.8569 to 0.8612~eV, a spread of 0.0043~eV (Table~\ref{tab:energy}). The RMS errors in the reconstructed warming response ranged from 2.92\% to 3.46\% of the measured warming maximum for each waveform measure. Recalculating the peak-amplitude medians from all recorded cooling and warming pulses in the same temperature windows changed the fitted value of $E_s$ by only 0.00015~eV.

\begin{table}[H]
\centering
\caption{Effective-energy comparison at the fixed release prefactor $10^{11}$~s$^{-1}$. Each observable has its own cooling reference and preparation observations. Values are shown to four decimal places for comparison; prefactor sensitivity is evaluated separately.}
\label{tab:energy}
\begin{tabular}{lrr}
\toprule
Observable & $E_s$ (eV) & RMS error (\%) \\
\midrule
Filtered peak & 0.8591 & 2.92 \\
Template amplitude & 0.8569 & 3.09 \\
Area 0--300~$\mu$s & 0.8586 & 3.17 \\
Area 0--600~$\mu$s & 0.8612 & 3.46 \\
\bottomrule
\end{tabular}

\end{table}

Applying the same model at $+530$~V gave an effective activation energy of 0.857~eV, within 0.3\% of the $-530$~V result. The model underestimated the $+530$~V warming peak amplitude by 13.5\%. Allowing the enhancing coefficient $g_s$ in Equation~\eqref{eq:observation} to vary with temperature while keeping $a_q$ independent of temperature reduced this shortfall to 1.6\% and gave an effective energy of 0.848~eV. When the warming peak region was withheld from the fit, this extension gave the largest reduction in prediction error in that region at $+750$~V.

The assumed attempt-to-escape frequency had a larger effect on the inferred energy. Figure~\ref{fig:kinetics}(d) shows how the fitted energy changes as the common attempt-to-escape frequency for the two trap populations varies from $10^9$ to $10^{13}$~s$^{-1}$. The remaining model parameters were refitted at each frequency. Over this range, $E_s$ increased from 0.753 to 0.968~eV for peak amplitude and from 0.752 to 0.967~eV for pulse area integrated over 0--300~$\mu$s. A time-of-flight analysis of \ase{} likewise estimated that a tenfold change in the assumed attempt-to-escape frequency would shift the inferred trap energies by 0.057~eV~\cite{Kasap2015}. The peak-amplitude fits nevertheless described the warming response with similar accuracy, with RMS errors between 2.73\% and 3.18\%.

The Arrhenius law explains how these different energies can describe the same warming data. At a given temperature, increasing the attempt-to-escape frequency raises the release rate, while increasing the activation energy lowers it. Near the warming maximum at 275~K, these effects nearly compensated. Across the full frequency range, the peak-amplitude fits gave release rates between $1.61\times10^{-5}$ and $1.83\times10^{-5}$~s$^{-1}$ (Table~\ref{tab:prefactor}). Within this model, the measurements therefore constrain the release rate near 275~K more closely than they constrain the activation energy alone. At the assumed attempt-to-escape frequency of $10^{11}$~s$^{-1}$, the fit gives an effective activation energy of 0.86~eV.

\begin{table}[H]
\centering
\caption{Prefactor sensitivity of peak and raw 0--300~$\mu$s area fits under the same protocol. The last column gives the Arrhenius release rate calculated from the peak-fit parameters at 275~K, expressed in units of $10^{-5}$~s$^{-1}$.}
\label{tab:prefactor}
\begin{tabular}{rrrr}
\toprule
$\nu$ (s$^{-1}$) & $E_s$, peak (eV) & $E_s$, area (eV) & $10^5 e_s(275\,\mathrm K)$ (s$^{-1}$) \\
\midrule
$10^{9}$ & 0.7526 & 0.7523 & 1.61 \\
$10^{10}$ & 0.8055 & 0.8051 & 1.73 \\
$10^{11}$ & 0.8591 & 0.8586 & 1.80 \\
$10^{12}$ & 0.9134 & 0.9127 & 1.83 \\
$10^{13}$ & 0.9680 & 0.9671 & 1.82 \\
\bottomrule
\end{tabular}

\end{table}

\subsection{Sensitivity to a distribution of activation energies}
The model assigns a single activation energy to each trap population. To test how this assumption affects the energy inferred for the enhancing population, the peak amplitude and the pulse area integrated over 0--300~$\mu$s were fitted again with a Gaussian distribution of activation energies for either population (Appendix~\ref{app:distributed}). The attempt-to-escape frequency was held at $10^{11}$~s$^{-1}$.

When the width of the enhancing population's energy distribution was fitted, it approached zero for both waveform measures under both assumptions about the initial trap occupation. Allowing a spread in the energies of the suppressing population gave fitted standard deviations of 0.025~eV for peak amplitude and 0.047~eV for pulse area. This improved agreement with the conditioning data and the warming-to-cooling ratios, although the RMS error in the reconstructed warming response increased slightly. In both fits, the activation energy of the enhancing population remained near 0.864~eV.

A separate fit tested how much the inferred energy would shift if the enhancing population had a finite width. For both waveform measures, fixing the standard deviation at 0.05~eV raised the fitted mean energy from 0.86 to 0.925~eV. The RMS error increased from 2.92\% to 3.43\% for peak amplitude and from 3.17\% to 3.69\% for pulse area. Thus, although the best fits favored a narrow distribution for the enhancing population, a distribution with a higher mean energy also reproduced the warming response with only a modest increase in error.

\section{Discussion}
\subsection{Thermal memory under continued pulsed illumination}
At all six bias conditions, the detector produced larger pulses near the warming maximum than it did during cooling at the same temperature. At $-530$~V, the pulse area increased by nearly the same factor as the pulse amplitude, while the pulse width changed by only about 6\%. The detector's sensitivity to a flash therefore depended on its prior thermal and illumination history, even when the temperature and applied bias were the same. Because warming followed cooling under continued illumination, the measurements do not independently resolve the effects of temperature history, accumulated illumination, and elapsed time.

The capture-and-release model offers a physical interpretation of this history dependence. By the end of room-temperature conditioning, the pulse amplitude had nearly stabilized. In the model, cooling slows the thermal release of trapped carriers while successive flashes continue to supply carriers for capture. Charge can therefore remain trapped through the cold hold, and additional carriers can occupy vacant traps. As the detector warms, thermal release becomes faster. By the time the detector passes through the same temperature again, the fraction of occupied traps can differ from its value during cooling. For the $-530$~V dataset, this difference accounts for the broad warming maximum in the fitted response.

The model with thermally activated release follows the rise and decline of the measured pulse amplitude more closely than the model based on elapsed time alone. A calibration taken during cooling can substantially underestimate the response to the same illumination during subsequent warming.

\subsection{Meaning of the effective activation energy}
In stabilized \ase{} films, charge trapped near the illuminated surface can screen the applied field and change the shape of the photocurrent transient~\cite{Jacobs2020}. Electron trapping has also been proposed to explain an increase in the steady-state, hole-dominated photocurrent of \ase{} near 250~K~\cite{Benkhedir2006}. In the present model, the two effective populations describe how changes in trap occupation can suppress or enhance the response to a flash. The effective activation energy $E_s$ describes how rapidly thermal release from the enhancing population increases with temperature. Above about 240~K, the difference in its occupation during warming and cooling accounts for most of the fitted enhancement. The subsequent decline in that enhancement therefore helps determine $E_s$. The fits at $+530$ and $-530$~V yield similar effective activation energies for thermal release from the enhancing population. Allowing $g_s$ to vary with temperature means that a given occupation of this population can have a different effect on pulse amplitude at different temperatures. Because electrons and holes both contribute to the measured signal at either polarity, the observed differences in thermal memory cannot be attributed uniquely to electron trapping, hole trapping, or charge retained near a particular electrode. 

At the assumed attempt-to-escape frequency of $10^{11}$~s$^{-1}$, the fitted energy is 0.86~eV (Table~\ref{tab:energy}). This value falls within the 0.6--1.1~eV range reported for \ase{} from thermally stimulated current measurements during warming in darkness~\cite{Hoshino1981}. In that study, a representative energy of 0.8~eV and a fitted time prefactor of $4.4\times10^{-12}$~s reproduced the overall shape of the current peak. The corresponding attempt-to-escape frequency of $2.3\times10^{11}$~s$^{-1}$ provides an experimental precedent for the scale assumed here. A similar attempt-to-escape frequency, $(2.6\pm1.5)\times10^{11}$~s$^{-1}$, was inferred from transient photocurrent measurements in \ase{} for a charged hole trap located $0.37\pm0.02$~eV above the valence-band mobility edge~\cite{Adriaenssens2008}.

Agreement between pulse amplitude and pulse area shows that the value near 0.86~eV is insensitive to the waveform measures tested. Its interpretation depends more strongly on the assumed release kinetics. Changing the attempt-to-escape frequency shifted the fitted energy while leaving the release rate near 275~K nearly unchanged. Allowing a finite spread of energies also admitted a higher mean energy with a similar warming response. The measurements thus constrain the thermal release rate of the enhancing population near the warming maximum. Assigning a unique trap depth would require independent information about the attempt-to-escape frequency and the distribution of trap energies.

\subsection{Comparison with thermally stimulated current measurements}
In a thermally stimulated current measurement, traps are populated before the sample is warmed in darkness. The measured current depends on the release and collection of those carriers. For first-order release, the shift in peak temperature between measurements at different heating rates can be used to estimate an activation energy. If the heating rate varies during a measurement, the relevant rate is its instantaneous value at the peak~\cite{Chen1977}.

In the present experiment, each flash both probes the detector response and supplies carriers that can fill vacant traps. The warming maximum near 275~K is therefore a maximum in the response to a flash. For a smooth pulse-amplitude curve, the response model gives the following condition at the time $t_m$ of that maximum,
\begin{equation}
 \left.\frac{d\ln A}{dt}\right|_{t_m}
 =\left[\frac{d\ln S}{dT}\frac{dT}{dt}
 -a_q\frac{dn_q}{dt}+g_s\frac{dn_s}{dt}\right]_{t_m}=0.
 \label{eq:maximum}
\end{equation}
The first term describes how the response would change with temperature if trap occupation were fixed. The other two terms describe how the changing occupations of the suppressing and enhancing populations affect the response. At the maximum, these contributions sum to zero. The peak temperature alone therefore cannot determine the release energy. The fit instead uses the measured temperature history to follow capture and release and compares the predicted response with the measurements during conditioning and at matched temperatures during cooling and warming.

The two experiments also integrate different signals over different time scales. Integrating a thermally stimulated current over the warming period gives the charge collected during that period~\cite{Chen1977}. Here, the amplified voltage is integrated over the first 300 or 600~$\mu$s after an individual flash. The increase in this area during warming shows that the enhancement extends beyond the pulse peak.

\subsection{Scope and further tests}
The warming enhancement was observed at all six bias conditions on one detector. All four waveform measures were derived from the same pulses in the $-530$~V dataset. Repeating the thermal cycle at that bias would test whether the warming excess and fitted release rate are reproducible. Measurements on additional detectors would show how much these quantities vary from device to device.

After the fitted warming interval ended, the pulse amplitude continued to decline near room temperature and fell below its end-of-conditioning value. A longer measurement under the same illumination would show whether that decline continues or levels off.

Two changes to the experiment would help distinguish the roles of optical filling and thermal release. Changing the interval between flashes while keeping the temperature history fixed would test how strongly the warming excess depends on continued illumination. Changing the heating rate while keeping the flash interval fixed would test how the temperature and magnitude of the warming maximum depend on the time spent warming. In both cases, the response measured during cooling would provide a reference at the same temperature and bias.

\section{Conclusions}
Under continued pulsed illumination, the windowless \ase{} photodetector showed thermal memory at all six bias conditions tested. At each warming maximum, the median pulse amplitude was 2.9--3.7 times its cooling value at the same temperature and bias. At $-530$~V near 275~K, the pulse amplitude and integrated area were both more than three times their cooling values, while the pulse width increased by only about 6\%.

For the $-530$~V dataset, a two-component capture-and-release model reproduced the rise and decline of the warming response more closely than either a single-component model or a model based on elapsed time alone. At an assumed attempt-to-escape frequency of $10^{11}$~s$^{-1}$, all four waveform measures gave an effective activation energy near 0.86~eV for the enhancing component. Varying that frequency shifted the inferred energy, while the fitted release rate near 275~K remained nearly unchanged. The measured thermal memory has a direct consequence for calibration: even at the same temperature and bias, a calibration obtained during cooling can substantially underestimate the response during subsequent warming.

\acknowledgments{The authors used ChatGPT (OpenAI, Astra) to prepare Figure~1, which combines measurements at $-530$~V in panel~1 with a schematic description of the capture-and-release model. The authors reviewed the figure and take responsibility for the content of this publication.}

\clearpage
\appendixstart
\appendix
\section{Model implementation and comparison protocols}
\label{app:model}
\subsection{Initialization, parameters and objective}
The single-energy model has seven fitted parameters,
\begin{equation}
 \boldsymbol\theta=(E_q,E_s,\log_{10}p_q,\log_{10}p_s,a_q,g_s,n_{s,0}).
\end{equation}
Both energies are bounded by 0.2--1.2~eV, logarithmic capture probabilities by $-7$ to $-0.3$, response coefficients by 0--30, and the initial enhancing occupancy by 0--1. For the periodic pre-update initial state of $q$,
\begin{equation}
 n_{q,0}=\frac{p_qd_q}{1-(1-p_q)d_q},\qquad
 d_q=\exp[-e_q(T_0)\overline{\Delta t}].
 \label{eq:initial_equilibrium}
\end{equation}
Here $T_0$ is the initial temperature and $\overline{\Delta t}$ is the mean recorded interval. The initial $s$ occupancy is fitted. Initialization describes the prepared detector at 5.5~h.

Let $f=-a_qn_q+g_sn_s$. Linear interpolation on the acquisition-time grid evaluates the states at the median cooling and warming times of each window. The predicted logarithm of the warming-to-cooling ratio is $r_j=f(t_{w,j})-f(t_{c,j})$. The reconstructed warming response is $\widehat A_{w,j}=A_{c,j}\exp r_j$. Centered preparation predictions include a small linear temperature term,
\begin{equation}
 u_\ell=f(t_{p,\ell})-\overline{f_p}
       +\eta_p(T_{p,\ell}-\overline T_p),\qquad \eta_p=0.02~\mathrm K^{-1}.
\end{equation}
The minimized composite objective is
\begin{equation}
 J=\sum_{j=1}^{N_T}\left[r_j-\ln\left(\frac{A_{w,j}}{A_{c,j}}\right)\right]^2
 +w_p^2\sum_{\ell=1}^{N_p}\left[u_\ell-
   \left(\ln A_{p,\ell}-\overline{\ln A_p}\right)\right]^2,
 \quad w_p=\lambda_p\sqrt{\frac{N_T}{N_p}}.
\end{equation}
The main comparison uses $N_T=58$, $N_p=5$ and $\lambda_p=8$. Each temperature window receives equal weight, independent of its record count. The preparation weight is phenomenological, and $J$ is a composite fitting criterion. Statistical uncertainty estimation would require a noise and correlation model. The log-ratio and centered-log residuals are unchanged by a unit conversion.

The normalized RMS response error, expressed as a percentage, is
\begin{equation}
 \varepsilon_A=\frac{100}{A_{w,\max}}
 \left[\frac{1}{N_T}\sum_{j=1}^{N_T}
  (\widehat A_{w,j}-A_{w,j})^2\right]^{1/2},
 \label{eq:amplitude_error}
\end{equation}
where $A_{w,\max}$ is the largest observed warming response among the fitted windows. This amplitude-space measure complements the log-response objective $J$.

The bounded nonlinear least-squares fits used the trust-region reflective algorithm in SciPy 1.16.3 (\texttt{scipy.optimize.least\_squares})~\cite{Virtanen2020}. The single-energy reference and its prefactor-sensitivity fits use three deterministic, locally perturbed starting points. Saved fit records retain objectives, convergence flags, parameters and distances to bounds. The variable-prefactor implementation reproduces the nominal state update at $\nu=10^{11}$~s$^{-1}$, and occupancies remain within [0,1]. Agreement among the starts establishes local numerical reproducibility.

\subsection{Restricted and elapsed-time models}
The enhancing-only comparator fixes $a_q=0$ and fits $(E_s,\log_{10}p_s,g_s,n_{s,0})$ using the same data, prefactor and preparation objective. A suppressing-only restriction fixes $g_s=0$ and fits its three remaining response parameters; its amplitude RMS error is essentially the same as the cooling-only reference. These comparisons are nested restrictions of the observation law.

An elapsed-time comparator represents two exponential relaxation modes with constant time scales:
\begin{equation}
 f_{\rm time}(t)=B_1\exp[-(t-t_0)/\tau_1]+B_2\exp[-(t-t_0)/\tau_2].
\end{equation}
It enters the same cooling--warming difference and centered preparation equation. Time constants are searched from 0.01 to $10^3$~h. For each pair of relaxation times, the two amplitudes were determined by linear least squares. A stable divided-difference basis includes the coincident-time-constant limit. Optimization from 14 starting points gives a best objective of 7.983, compared with 0.301 for the nominal activated model.

\subsection{Numerical and fitting sensitivity}
In first-order trap kinetics, capture is proportional to the fraction of vacant traps and emission to the fraction of occupied traps~\cite{ShockleyRead1952}. To test the approximation of filling traps in discrete steps, an alternative model treats capture under pulsed illumination as continuous, with an effective rate $c_i$. The occupied fraction then evolves according to
\begin{equation}
 \frac{dn_i}{dt}=c_i(1-n_i)-e_i(T)n_i,\qquad
 c_i=-\frac{\ln(1-p_i)}{\overline{\Delta t}}.
\end{equation}
Applying the integrating-factor solution with midpoint $e_i$ held constant over an interval gives
\begin{equation}
 n_{i,j+1}=\frac{c_i}{c_i+e_i}
 +\left(n_{i,j}-\frac{c_i}{c_i+e_i}\right)
   \exp[-(c_i+e_i)\Delta t_j].
\end{equation}
The $q$ component is initialized at $c_q/(c_q+e_q(T_0))$. Refitting gives $E_s=0.85922$~eV and a peak-response RMS error of 2.92\%, compared with 0.85915~eV and 2.92\% for the discrete update. The effective energy is insensitive to this tested redistribution of capture within an interval.

Changing $\lambda_p$ from its nominal value 8 to 2 or 16 gives peak-based energies of 0.86051 and 0.85929~eV, respectively. Setting the preparation temperature term to zero, $\eta_p=0$, gives 0.85930~eV. These preparation choices have a small effect on $E_s$ in the tests performed. For each of the four waveform measures, shifting $E_s$ by either $+0.03$ or $-0.03$~eV and refitting the other six parameters increased $J$. These calculations measure local sensitivity to energy within the selected objective.

Excluding all windows below 220~K gives peak-based $E_s\simeq0.8636$~eV but leaves the $q$ component poorly determined. Both fits with higher response-coefficient ceilings (120 and 480) used the same 38 temperature windows, with centers from 220.5 to 294.5~K. Raising the response-coefficient ceiling from 30 to 120 pushes $a_q$ to the new ceiling with little improvement in the objective function. With a ceiling of 480 the optimum reaches the lower capture-probability bound, while $E_s$ is unchanged to four decimal places. This bound-limited behavior shows the importance of the lower-temperature shoulder for determining the second response component.
\subsection{Distributed effective energies}
\label{app:distributed}
Hoshino and Miyata interpreted their method-dependent TSC energies as evidence for distributed trapping levels~\cite{Hoshino1981}. To test sensitivity to energy width under the present protocol, each effective component can be extended to a normalized Gaussian energy weight,
\begin{equation}
 \rho_i(E)=C_i^{-1}\exp\left[-\frac{(E-\mu_i)^2}{2\sigma_i^2}\right],\quad E>0,
 \qquad \overline n_i(t)=\int_0^\infty\rho_i(E)n_i(E,t)\,dE,
\end{equation}
where $C_i$ normalizes the weight over positive energies. Truncation at zero has a negligible effect on the Gaussian mean and standard deviation for the reported solutions. Each $n_i(E,t)$ follows Equation~\eqref{eq:update} along the complete measured history, with $\nu=10^{11}$~s$^{-1}$. Capture probability and response coupling are shared across the energies of each component. The observation law uses $f=-a_q\overline n_q+g_s\overline n_s$. At $\sigma_i=0$, the model recovers the single-energy reference and its objective for both observables. Mean energies retain the original bounds, and standard deviations are bounded by 0--0.12~eV. Each freely fitted width adds one parameter.

The occupancy at each $q$ energy starts at its periodic equilibrium, evaluated using Equation~\eqref{eq:initial_equilibrium}. For the primary $s$ preparation, the fitted initial occupancy at $\mu_s$, denoted $\alpha_s$, defines
\begin{equation}
 \operatorname{logit}n_{s,0}(E)=\operatorname{logit}\alpha_s
 +\operatorname{logit}n_{s,\mathrm{eq}}(E)
 -\operatorname{logit}n_{s,\mathrm{eq}}(\mu_s),
\end{equation}
where $n_{s,\mathrm{eq}}(E)$ is the periodic equilibrium occupancy at the initial temperature and $\operatorname{logit}x=\ln[x/(1-x)]$. A second preparation assigns the same initial occupancy to every energy. Both assumptions give fitted $\sigma_s<10^{-4}$~eV for peak and 0--300~$\mu$s area, effectively the single-energy boundary at the numerical resolution of these fits. Allowing both widths to vary gives the same narrow-$s$ limit in local multistart fits. Width sensitivity is assessed by fixing the width and refitting the remaining parameters, as shown below.

Table~\ref{tab:distributed} compares the single-energy reference, a Gaussian $q$ component and a fixed-width $s$ example. Broadening $q$ lowers the composite objective by about 15\% for peak response and 20\% for area. Both the warming log-ratio and preparation terms improve. The amplitude RMS error increases slightly because the composite criterion gives substantial influence to the lower-amplitude shoulder. The fitted standard deviation of $q$ ranges from 0.025 to 0.047~eV across the two observables, while $\mu_s$ stays near 0.864~eV. This extraction dependence limits the interpretation of $\sigma_q$ as a material parameter.

\begin{table}[H]
\centering
\small
\caption{Gaussian energy-distribution sensitivity for peak response and raw 0--300~$\mu$s area at $\nu=10^{11}$~s$^{-1}$. Widths are standard deviations, and $\mu_s=E_s$ when $\sigma_s=0$. The fixed-$\sigma_s$ example sets $\sigma_s=0.05$~eV and refits the seven original parameters; Gaussian-$q$ fits have eight parameters. RMS error is normalized to the observed warming maximum.}
\label{tab:distributed}
\begin{tabular}{llrrrrr}
\toprule
Observable & Model & $\mu_s$ & $\sigma_q$ & $\sigma_s$ & $J$ & RMS error (\%) \\
 & & (eV) & (eV) & (eV) & & \\
\midrule
Peak & Single energies & 0.8591 & 0.000 & 0.000 & 0.301 & 2.92 \\
Peak & Gaussian $q$ & 0.8637 & 0.025 & 0.000 & 0.256 & 3.06 \\
Peak & Fixed $\sigma_s$ & 0.9247 & 0.000 & 0.050 & 0.346 & 3.43 \\
\midrule
Area & Single energies & 0.8586 & 0.000 & 0.000 & 0.505 & 3.17 \\
Area & Gaussian $q$ & 0.8645 & 0.047 & 0.000 & 0.404 & 3.43 \\
Area & Fixed $\sigma_s$ & 0.9251 & 0.000 & 0.050 & 0.552 & 3.69 \\
\bottomrule
\end{tabular}

\end{table}

\begin{figure}[H]
\centering
\includegraphics[width=0.95\linewidth]{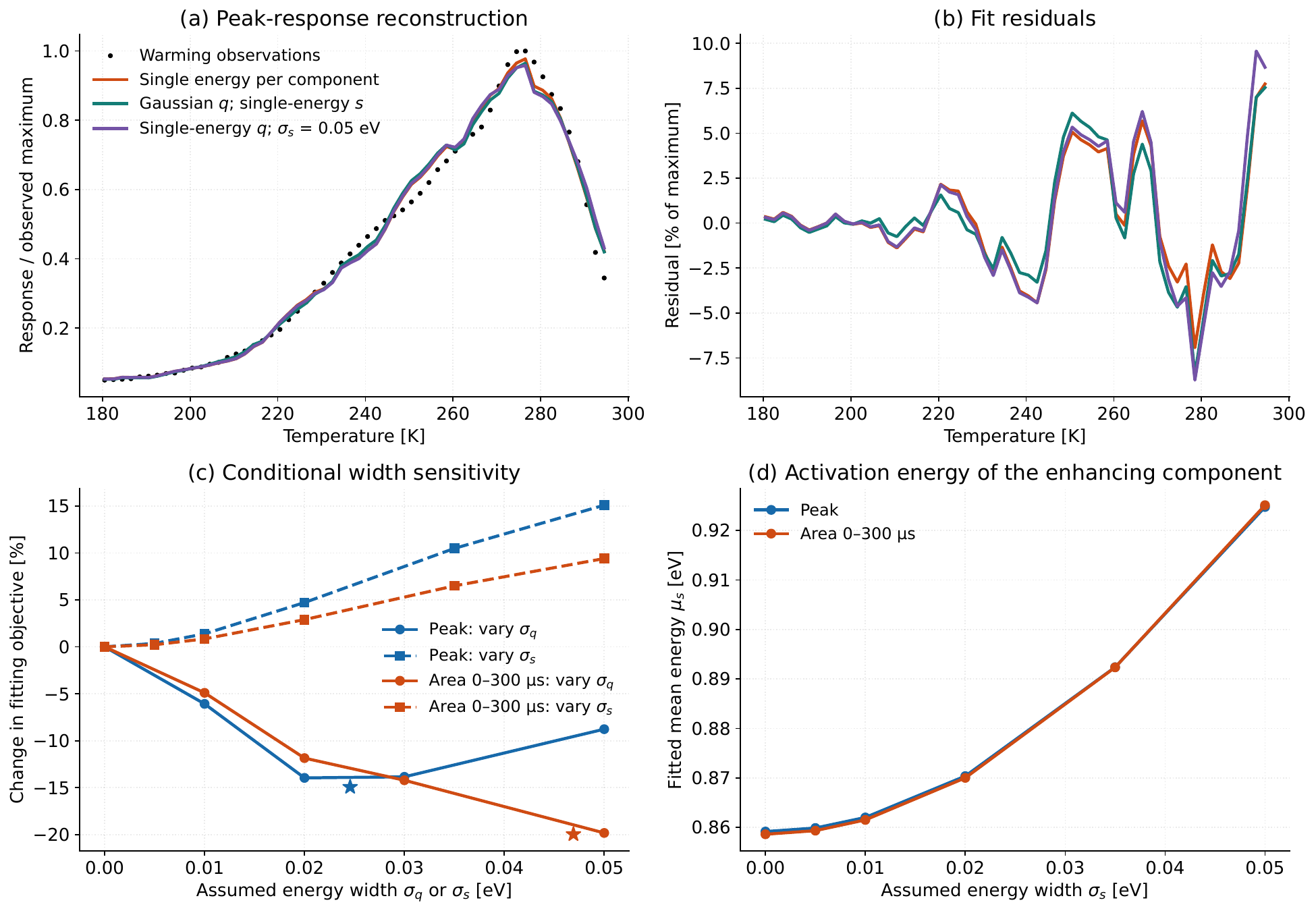}
\caption{Distributed-energy sensitivity for $-530$~V at $\nu=10^{11}$~s$^{-1}$. (a,b) Peak-response predictions and amplitude residuals for the single-energy reference, Gaussian-$q$ fit and fixed $\sigma_s=0.05$~eV example.
(c) Percent change in the fitting objective relative to the single-energy fit for each observable. The widths $\sigma_q$ and $\sigma_s$ are the standard deviations of the Gaussian activation-energy distributions for the suppressing and enhancing components, respectively. Each curve varies one width, holds the other at zero and refits the remaining parameters at each point. Stars mark the fits in which $\sigma_q$ was also allowed to vary.
(d) Fitted mean activation energy $\mu_s$ of the enhancing component as a function of its assumed width $\sigma_s$, for pulse amplitude and pulse area integrated over 0--300~$\mu$s.}
\label{fig:distributed}
\end{figure}

A finite $s$ width trades against its mean, initial occupation and response coupling (Figure~\ref{fig:distributed}). At $\sigma_s=0.05$~eV, the refitted mean is 0.925~eV for both observables. Peak RMS error rises from 2.92\% to 3.43\%, and area RMS error from 3.17\% to 3.69\%. Broader energy weights can therefore retain similar response curves while shifting the fitted mean. These profiles quantify sensitivity within the composite objective; a calibrated noise and correlation model would be needed to assign a statistical interval to the width.

The energy average was evaluated using Gauss--Hermite quadrature. Free-$\sigma_s$ fits use four local starts for each observable and preparation assumption; both-width fits use three. Joint-width solutions are also checked with two starts at 49 nodes for peak response and 97 for area. For the Gaussian $q$ fits, the final quadrature refinement increased the number of nodes from 25 to 49 for peak amplitude and from 97 to 193 for pulse area integrated over 0--300~$\mu$s. With the fitted parameters held fixed, every warming and weighted conditioning residual changed by less than $4\times10^{-6}$. The fixed $\sigma_s=0.05$~eV examples are checked through 97 nodes. The assumed Gaussian shape and common capture and coupling make $\rho_i$ an effective response weight. Relating it to an absolute trap density requires independent constraints on filling and signal conversion.

\section{Release-prefactor dependence}
\label{app:sensitivity}
Table~\ref{tab:prefactor} gives common-protocol fits with both state prefactors set to the listed value and the other parameters refitted. Increasing the assumed attempt-to-escape frequency produced nearly the same shift in fitted energy for peak amplitude and pulse area. None of the fitted parameters reached its bounds during the prefactor sweep. The fitted release rate near 275~K changes much less than the energy. The Arrhenius law explains this correlation. If the fitted release rate $e(T_*)=\nu\exp[-E/(\kb T_*)]$ remains nearly constant at a characteristic temperature $T_*$ as the prefactor changes from $\nu$ to $\nu'$, the corresponding energy shift is
\begin{equation}
 \Delta E\simeq\kb T_*\ln(\nu'/\nu).
\end{equation}
The table reports the dependence on the assumed prefactor. Independent constraints on $\nu$ would narrow the associated range of effective activation energies.

\reftitle{References}
\bibliography{references}

@article{Rooks2026Characterization,
 author = {Rooks, M. and Abbaszadeh, S. and Asaadi, J. and Chirayath, V. A. and Febbraro, M. and Garc{\'{i}}a-Peris, M. {\'{A}}. and Gramellini, E. and Hellier, K. and Sudarsan, B. and Tzoka, I.},
 title = {Characterization of lateral amorphous selenium photodetectors for low-photon and {VUV} detection at cryogenic temperatures},
 journal = {Journal of Instrumentation},
 volume = {21}, number = {01}, pages = {P01032}, year = {2026},
 doi = {10.1088/1748-0221/21/01/P01032}
}

@article{Rooks2026Transport,
 author = {Rooks, M. and Abbaszadeh, S. and Asaadi, J. and Chirayath, V. A. and Garc{\'{i}}a-Peris, M. {\'{A}}. and Gramellini, E. and Hellier, K. and Sudarsan, B. and Tzoka, I.},
 title = {Charge transport and multiplication in lateral amorphous selenium devices under cryogenic conditions},
 journal = {Physica B: Condensed Matter},
 volume = {739}, pages = {418976}, year = {2026},
 doi = {10.1016/j.physb.2026.418976}
}

@article{Rooks2023,
 author = {Rooks, M. and Abbaszadeh, S. and Asaadi, J. and Febbraro, M. and Gladen, R. W. and Gramellini, E. and Hellier, K. and Blaszczyk, F. Maria and McDonald, A. D.},
 title = {Development of a novel, windowless, amorphous selenium based photodetector for use in liquid noble detectors},
 journal = {Journal of Instrumentation},
 volume = {18}, number = {01}, pages = {P01029}, year = {2023},
 doi = {10.1088/1748-0221/18/01/P01029},
 note = {Preprint arXiv:2207.11127 (2022)}
}

@article{Hoshino1981,
 author = {Hoshino, Yasushi and Miyata, Hiroyuki},
 title = {Thermally stimulated currents in amorphous selenium: Relationship to trapping levels and the noncrystalline state},
 journal = {Journal of Applied Physics},
 volume = {52}, number = {10}, pages = {6214--6217}, year = {1981},
 doi = {10.1063/1.328561}
}

@article{Chen1977,
 author = {Chen, Reuven},
 title = {On the analysis of thermally stimulated processes},
 journal = {Journal of Electrostatics},
 volume = {3}, number = {1--3}, pages = {15--24}, year = {1977},
 doi = {10.1016/0304-3886(77)90070-5}
}

@article{Jacobs2020,
 author = {Jacobs, Janet and Belev, George and Brookfield, Adam and Tuna, Floriana and Kasap, Safa and Curry, Richard J.},
 title = {Frequency- and time-resolved photocurrents in vacuum-deposited stabilised {a-Se} films: the role of valence alternation defects},
 journal = {Journal of Materials Science: Materials in Electronics},
 volume = {31}, pages = {15489--15504}, year = {2020},
 doi = {10.1007/s10854-020-04111-1}
}

@article{Tabak1970,
 author = {Tabak, Mark D.},
 title = {Temperature Dependence of Hole Transport in Vitreous Selenium},
 journal = {Physical Review B},
 volume = {2}, pages = {2104}, year = {1970},
 doi = {10.1103/PhysRevB.2.2104}
}

@article{Li2021,
 author = {Li, Xinran and Chavarria, Alvaro E. and Bogdanovich, Snezana and Galbiati, Cristiano and Piers, Alexander and Polischuk, Brad},
 title = {Measurement of the ionization response of amorphous selenium with 122~keV $\gamma$ rays},
 journal = {Journal of Instrumentation},
 volume = {16}, number = {06}, pages = {P06018}, year = {2021},
 doi = {10.1088/1748-0221/16/06/P06018}
}

@article{Kang1991,
 author = {Kang, T. W. and Tong, C. and Leem, J. Y. and Kim, T. W.},
 title = {Thermally stimulated current of amorphous selenium},
 journal = {Journal of Applied Physics},
 volume = {69}, number = {5}, pages = {3115--3118}, year = {1991},
 doi = {10.1063/1.348577}
}

@article{Kabir2013,
 author = {Kabir, M. Z. and Imam, Safayat-Al},
 title = {Transient and steady-state dark current mechanisms in amorphous selenium avalanche radiation detectors},
 journal = {Applied Physics Letters},
 volume = {102}, number = {15}, pages = {153515}, year = {2013},
 doi = {10.1063/1.4802840}
}

@article{Virtanen2020,
 author = {Virtanen, Pauli and Gommers, Ralf and Oliphant, Travis E. and Haberland, Matt and Reddy, Tyler and Cournapeau, David and Burovski, Evgeni and Peterson, Pearu and Weckesser, Warren and Bright, Jonathan and van der Walt, St{\'e}fan J. and Brett, Matthew and Wilson, Joshua and Millman, K. Jarrod and Mayorov, Nikolay and Nelson, Andrew R. J. and Jones, Eric and Kern, Robert and Larson, Eric and Carey, C J and Polat, {\.I}lhan and Feng, Yu and Moore, Eric W. and VanderPlas, Jake and Laxalde, Denis and Perktold, Josef and Cimrman, Robert and Henriksen, Ian and Quintero, E. A. and Harris, Charles R. and Archibald, Anne M. and Ribeiro, Ant{\^o}nio H. and Pedregosa, Fabian and van Mulbregt, Paul and {SciPy 1.0 Contributors}},
 title = {{SciPy} 1.0: Fundamental Algorithms for Scientific Computing in {Python}},
 journal = {Nature Methods},
 volume = {17}, number = {3}, pages = {261--272}, year = {2020},
 doi = {10.1038/s41592-019-0686-2}
}

@article{ShockleyRead1952,
 author = {Shockley, W. and Read, Jr., W. T.},
 title = {Statistics of the Recombinations of Holes and Electrons},
 journal = {Physical Review},
 volume = {87}, number = {5}, pages = {835--842}, year = {1952},
 doi = {10.1103/PhysRev.87.835}
}

@article{Kasap2015,
 author = {Kasap, Safa and Koughia, Cyril and Berashevich, Julia and Johanson, Robert and Reznik, Alla},
 title = {Charge transport in pure and stabilized amorphous selenium: re-examination of the density of states distribution in the mobility gap and the role of defects},
 journal = {Journal of Materials Science: Materials in Electronics},
 volume = {26}, pages = {4644--4658}, year = {2015},
 doi = {10.1007/s10854-015-3069-1}
}

@article{Benkhedir2006,
 author = {Benkhedir, M. L. and Brinza, M. and Qamhieh, N. and Adriaenssens, G. J.},
 title = {Discrete defect levels in the amorphous selenium bandgap},
 journal = {Journal of Non-Crystalline Solids},
 volume = {352}, pages = {1543--1546}, year = {2006},
 doi = {10.1016/j.jnoncrysol.2005.10.048}
}

@article{Adriaenssens2008,
 author = {Adriaenssens, G. J. and Benkhedir, M. L.},
 title = {Energy levels and charge state of intrinsic defects in amorphous selenium},
 journal = {Journal of Non-Crystalline Solids},
 volume = {354}, pages = {2687--2690}, year = {2008},
 doi = {10.1016/j.jnoncrysol.2007.09.057}
}

@article{RandallWilkins1945,
  author  = {Randall, J. T. and Wilkins, M. H. F.},
  title   = {Phosphorescence and electron traps. {I}. The study of trap distributions},
  journal = {Proceedings of the Royal Society of London. Series A. Mathematical and Physical Sciences},
  year    = {1945},
  volume  = {184},
  number  = {999},
  pages   = {365--389},
  doi     = {10.1098/rspa.1945.0024}
}

@article{GarlickGibson1948,
  author  = {Garlick, G. F. J. and Gibson, A. F.},
  title   = {The electron trap mechanism of luminescence in sulphide and silicate phosphors},
  journal = {Proceedings of the Physical Society},
  year    = {1948},
  volume  = {60},
  number  = {6},
  pages   = {574--590},
  doi     = {10.1088/0959-5309/60/6/308}
}

\end{document}